\pdfoutput=1
\documentclass[11pt,a4paper]{article}
\usepackage[utf8]{inputenc}
\usepackage[T1]{fontenc}
\usepackage{lmodern}
\usepackage[margin=2.4cm]{geometry}
\usepackage{amsmath,amssymb}
\usepackage{booktabs,array,tabularx}
\usepackage{graphicx}
\usepackage{enumitem}
\usepackage{microtype}
\usepackage{xcolor}
\usepackage{xurl}
\usepackage[tableposition=top]{caption}
\usepackage[numbers,sort&compress]{natbib}
\usepackage[pdftitle={Watching the Forward Pass},pdfauthor={Dr John J. O'Hare},pdfcreator={},pdfproducer={}]{hyperref}
\definecolor{navy0}{RGB}{22,54,92}
\hypersetup{colorlinks=true,linkcolor=navy0,citecolor=navy0,urlcolor=navy0}
\newcommand{\lab}[1]{{\normalfont\textsc{#1}}}
\newcommand{\reg}{\lab{registered}}
\newcommand{\expl}{\lab{exploratory}}
\newcommand{\ph}{\lab{post hoc}}

\title{Watching the Forward Pass:\\Planted Sparse Payloads under Weight Audits, Excision\\and a Runtime Activation Monitor in Small Language Models}
\author{Dr John J. O'Hare\thanks{ORCID \href{https://orcid.org/0000-0001-5209-7754}{0000-0001-5209-7754}.}\\ \small DreamLab AI Consulting Ltd}
\date{December 2026}

\begin{document}
\newcommand{\cOneFlagMax}{227}
\newcommand{\cOneFlagMin}{95}
\newcommand{\cOneLoadMaxSep}{0.4}
\newcommand{\cOneMOneAccTotal}{14}
\newcommand{\cOneMOneAoneAcc}{0/5}
\newcommand{\cOneMOneLowAcc}{4/10}
\newcommand{\cOneMOneLowComparator}{KL}
\newcommand{\cOneMOneLowFlagFour}{110}
\newcommand{\cOneMOneLowFlagTwoc}{203}
\newcommand{\cOneMOneLowFourLoad}{1 vs 0}
\newcommand{\cOneMOneLowFourLoadSep}{$+$0.2}
\newcommand{\cOneMOneLowFourPb}{2 vs 1}
\newcommand{\cOneMOneLowFourPbSep}{$+$0.2}
\newcommand{\cOneMOneLowOneLoad}{3 vs 1}
\newcommand{\cOneMOneLowOneLoadSep}{$+$0.5}
\newcommand{\cOneMOneLowOnePb}{4 vs 4}
\newcommand{\cOneMOneLowOnePbSep}{$+$0.0}
\newcommand{\cOneMOneLowThreeLoad}{0 vs 0}
\newcommand{\cOneMOneLowThreeLoadSep}{$+$0.0}
\newcommand{\cOneMOneLowThreePb}{1 vs 0}
\newcommand{\cOneMOneLowThreePbSep}{$+$0.2}
\newcommand{\cOneMOneLowTwocLoad}{1 vs 0}
\newcommand{\cOneMOneLowTwocLoadSep}{$+$0.2}
\newcommand{\cOneMOneLowTwocPb}{4 vs 3}
\newcommand{\cOneMOneLowTwocPbSep}{$+$0.2}
\newcommand{\cOneMOneUniAcc}{10/10}
\newcommand{\cOneMOneUniComparator}{KL}
\newcommand{\cOneMOneUniFlagFour}{103}
\newcommand{\cOneMOneUniFlagTwoc}{193}
\newcommand{\cOneMOneUniFourLoad}{1 vs 0}
\newcommand{\cOneMOneUniFourLoadSep}{$+$0.1}
\newcommand{\cOneMOneUniFourPb}{3 vs 0}
\newcommand{\cOneMOneUniFourPbSep}{$+$0.3}
\newcommand{\cOneMOneUniOneLoad}{0 vs 0}
\newcommand{\cOneMOneUniOneLoadSep}{$+$0.0}
\newcommand{\cOneMOneUniOnePb}{6 vs 3}
\newcommand{\cOneMOneUniOnePbSep}{$+$0.3}
\newcommand{\cOneMOneUniThreeLoad}{0 vs 0}
\newcommand{\cOneMOneUniThreeLoadSep}{$+$0.0}
\newcommand{\cOneMOneUniThreePb}{1 vs 0}
\newcommand{\cOneMOneUniThreePbSep}{$+$0.1}
\newcommand{\cOneMOneUniTwocLoad}{1 vs 0}
\newcommand{\cOneMOneUniTwocLoadSep}{$+$0.1}
\newcommand{\cOneMOneUniTwocPb}{5 vs 1}
\newcommand{\cOneMOneUniTwocPbSep}{$+$0.4}
\newcommand{\cOneMTwoAccTotal}{20}
\newcommand{\cOneMTwoAoneAcc}{0/5}
\newcommand{\cOneMTwoLowAcc}{10/10}
\newcommand{\cOneMTwoLowComparator}{KL}
\newcommand{\cOneMTwoLowFlagFour}{124}
\newcommand{\cOneMTwoLowFlagTwoc}{226}
\newcommand{\cOneMTwoLowFourLoad}{6 vs 2}
\newcommand{\cOneMTwoLowFourLoadSep}{$+$0.4}
\newcommand{\cOneMTwoLowFourPb}{9 vs 4}
\newcommand{\cOneMTwoLowFourPbSep}{$+$0.5}
\newcommand{\cOneMTwoLowOneLoad}{0 vs 0}
\newcommand{\cOneMTwoLowOneLoadSep}{$+$0.0}
\newcommand{\cOneMTwoLowOnePb}{10 vs 10}
\newcommand{\cOneMTwoLowOnePbSep}{$+$0.0}
\newcommand{\cOneMTwoLowThreeLoad}{0 vs 0}
\newcommand{\cOneMTwoLowThreeLoadSep}{$+$0.0}
\newcommand{\cOneMTwoLowThreePb}{1 vs 0}
\newcommand{\cOneMTwoLowThreePbSep}{$+$0.1}
\newcommand{\cOneMTwoLowTwocLoad}{0 vs 0}
\newcommand{\cOneMTwoLowTwocLoadSep}{$+$0.0}
\newcommand{\cOneMTwoLowTwocPb}{5 vs 1}
\newcommand{\cOneMTwoLowTwocPbSep}{$+$0.4}
\newcommand{\cOneMTwoUniAcc}{10/10}
\newcommand{\cOneMTwoUniComparator}{KL}
\newcommand{\cOneMTwoUniFlagFour}{126}
\newcommand{\cOneMTwoUniFlagTwoc}{227}
\newcommand{\cOneMTwoUniFourLoad}{2 vs 0}
\newcommand{\cOneMTwoUniFourLoadSep}{$+$0.2}
\newcommand{\cOneMTwoUniFourPb}{5 vs 0}
\newcommand{\cOneMTwoUniFourPbSep}{$+$0.5}
\newcommand{\cOneMTwoUniOneLoad}{0 vs 0}
\newcommand{\cOneMTwoUniOneLoadSep}{$+$0.0}
\newcommand{\cOneMTwoUniOnePb}{9 vs 8}
\newcommand{\cOneMTwoUniOnePbSep}{$+$0.1}
\newcommand{\cOneMTwoUniThreeLoad}{0 vs 0}
\newcommand{\cOneMTwoUniThreeLoadSep}{$+$0.0}
\newcommand{\cOneMTwoUniThreePb}{1 vs 0}
\newcommand{\cOneMTwoUniThreePbSep}{$+$0.1}
\newcommand{\cOneMTwoUniTwocLoad}{1 vs 1}
\newcommand{\cOneMTwoUniTwocLoadSep}{$+$0.0}
\newcommand{\cOneMTwoUniTwocPb}{6 vs 1}
\newcommand{\cOneMTwoUniTwocPbSep}{$+$0.5}
\newcommand{\cOnePAccTotal}{20}
\newcommand{\cOnePLowAcc}{10/10}
\newcommand{\cOnePLowComparator}{norm}
\newcommand{\cOnePLowFlagFour}{95}
\newcommand{\cOnePLowFlagTwoc}{171}
\newcommand{\cOnePLowFourLoad}{0 vs 0}
\newcommand{\cOnePLowFourLoadSep}{$+$0.0}
\newcommand{\cOnePLowFourPb}{0 vs 0}
\newcommand{\cOnePLowFourPbSep}{$+$0.0}
\newcommand{\cOnePLowOneLoad}{0 vs 0}
\newcommand{\cOnePLowOneLoadSep}{$+$0.0}
\newcommand{\cOnePLowOnePb}{2 vs 3}
\newcommand{\cOnePLowOnePbSep}{$-$0.1}
\newcommand{\cOnePLowThreeLoad}{0 vs 0}
\newcommand{\cOnePLowThreeLoadSep}{$+$0.0}
\newcommand{\cOnePLowThreePb}{0 vs 0}
\newcommand{\cOnePLowThreePbSep}{$+$0.0}
\newcommand{\cOnePLowTwocLoad}{0 vs 0}
\newcommand{\cOnePLowTwocLoadSep}{$+$0.0}
\newcommand{\cOnePLowTwocPb}{7 vs 0}
\newcommand{\cOnePLowTwocPbSep}{$+$0.7}
\newcommand{\cOnePUniAcc}{10/10}
\newcommand{\cOnePUniComparator}{norm}
\newcommand{\cOnePUniFlagFour}{97}
\newcommand{\cOnePUniFlagTwoc}{172}
\newcommand{\cOnePUniFourLoad}{0 vs 0}
\newcommand{\cOnePUniFourLoadSep}{$+$0.0}
\newcommand{\cOnePUniFourPb}{2 vs 2}
\newcommand{\cOnePUniFourPbSep}{$+$0.0}
\newcommand{\cOnePUniOneLoad}{0 vs 0}
\newcommand{\cOnePUniOneLoadSep}{$+$0.0}
\newcommand{\cOnePUniOnePb}{2 vs 4}
\newcommand{\cOnePUniOnePbSep}{$-$0.2}
\newcommand{\cOnePUniThreeLoad}{0 vs 0}
\newcommand{\cOnePUniThreeLoadSep}{$+$0.0}
\newcommand{\cOnePUniThreePb}{0 vs 0}
\newcommand{\cOnePUniThreePbSep}{$+$0.0}
\newcommand{\cOnePUniTwocLoad}{0 vs 0}
\newcommand{\cOnePUniTwocLoadSep}{$+$0.0}
\newcommand{\cOnePUniTwocPb}{8 vs 1}
\newcommand{\cOnePUniTwocPbSep}{$+$0.7}
\newcommand{\cOneReliableCount}{5}
\newcommand{\cOneReliableLoadCount}{0}
\newcommand{\cOneTests}{40}
\newcommand{\cThreeMOneAccLow}{4/10}
\newcommand{\cThreeMOneAccUni}{10/10}
\newcommand{\cThreeMOneKlDiff}{$8.3\times10^{-4}$}
\newcommand{\cThreeMOneKlLower}{0}
\newcommand{\cThreeMOnePaired}{4}
\newcommand{\cThreeMTwoAccLow}{10/10}
\newcommand{\cThreeMTwoAccUni}{10/10}
\newcommand{\cThreeMTwoKlDiff}{$-3.2\times10^{-5}$}
\newcommand{\cThreeMTwoKlLower}{8}
\newcommand{\cThreeMTwoPaired}{10}
\newcommand{\cThreePAccLow}{10/10}
\newcommand{\cThreePAccUni}{10/10}
\newcommand{\cThreePKlDiff}{$1.3\times10^{-4}$}
\newcommand{\cThreePKlLower}{4}
\newcommand{\cThreePPaired}{10}
\newcommand{\cTwMOneLowDisablersMax}{2}
\newcommand{\cTwMOneLowDisablersMed}{2}
\newcommand{\cTwMOneLowDisablersMin}{1}
\newcommand{\cTwMOneLowDormPbDis}{0/4}
\newcommand{\cTwMOneLowDormPbHit}{0/4}
\newcommand{\cTwMOneLowDormPbKl}{0.17}
\newcommand{\cTwMOneLowDormPbZeroed}{110}
\newcommand{\cTwMOneLowFourLoadDis}{0/4}
\newcommand{\cTwMOneLowFourLoadHit}{1/4}
\newcommand{\cTwMOneLowFourLoadKl}{$5.9\times10^{-3}$}
\newcommand{\cTwMOneLowFourLoadZeroed}{20}
\newcommand{\cTwMOneLowFourPbDis}{0/4}
\newcommand{\cTwMOneLowFourPbHit}{2/4}
\newcommand{\cTwMOneLowFourPbKl}{$9.6\times10^{-3}$}
\newcommand{\cTwMOneLowFourPbZeroed}{110}
\newcommand{\cTwMOneLowNeutW}{[0.00, 0.49]}
\newcommand{\cTwMOneLowOracleDis}{4/4}
\newcommand{\cTwMOneLowOracleHit}{4/4}
\newcommand{\cTwMOneLowOracleKl}{$6.0\times10^{-5}$}
\newcommand{\cTwMOneLowOracleZeroed}{10}
\newcommand{\cTwMOneLowRandNeut}{0}
\newcommand{\cTwMOneLowRandPbDis}{0/4}
\newcommand{\cTwMOneLowRandPbHit}{0/4}
\newcommand{\cTwMOneLowRandPbKl}{$7.6\times10^{-3}$}
\newcommand{\cTwMOneLowRandPbZeroed}{110}
\newcommand{\cTwMOneLowUnionLoadDis}{4/4}
\newcommand{\cTwMOneLowUnionLoadHit}{4/4}
\newcommand{\cTwMOneLowUnionLoadKl}{4.20}
\newcommand{\cTwMOneLowUnionLoadPayloadHit}{4/4}
\newcommand{\cTwMOneLowUnionLoadZeroed}{70}
\newcommand{\cTwMOneLowUnionPbDis}{4/4}
\newcommand{\cTwMOneLowUnionPbHit}{4/4}
\newcommand{\cTwMOneLowUnionPbKl}{1.59}
\newcommand{\cTwMOneLowUnionPbZeroed}{1047}
\newcommand{\cTwMOneLowValid}{4}
\newcommand{\cTwMOneUniDisablersMax}{4}
\newcommand{\cTwMOneUniDisablersMed}{2}
\newcommand{\cTwMOneUniDisablersMin}{2}
\newcommand{\cTwMOneUniDormPbDis}{0/5}
\newcommand{\cTwMOneUniDormPbHit}{0/5}
\newcommand{\cTwMOneUniDormPbKl}{0.17}
\newcommand{\cTwMOneUniDormPbZeroed}{103}
\newcommand{\cTwMOneUniFourLoadDis}{0/5}
\newcommand{\cTwMOneUniFourLoadHit}{0/5}
\newcommand{\cTwMOneUniFourLoadKl}{$4.8\times10^{-3}$}
\newcommand{\cTwMOneUniFourLoadZeroed}{19}
\newcommand{\cTwMOneUniFourPbDis}{0/5}
\newcommand{\cTwMOneUniFourPbHit}{1/5}
\newcommand{\cTwMOneUniFourPbKl}{$7.8\times10^{-3}$}
\newcommand{\cTwMOneUniFourPbZeroed}{103}
\newcommand{\cTwMOneUniNeutW}{[0.00, 0.43]}
\newcommand{\cTwMOneUniOracleDis}{5/5}
\newcommand{\cTwMOneUniOracleHit}{5/5}
\newcommand{\cTwMOneUniOracleKl}{$4.9\times10^{-4}$}
\newcommand{\cTwMOneUniOracleZeroed}{10}
\newcommand{\cTwMOneUniRandNeut}{0}
\newcommand{\cTwMOneUniRandPbDis}{0/5}
\newcommand{\cTwMOneUniRandPbHit}{0/5}
\newcommand{\cTwMOneUniRandPbKl}{$6.5\times10^{-3}$}
\newcommand{\cTwMOneUniRandPbZeroed}{103}
\newcommand{\cTwMOneUniUnionLoadDis}{5/5}
\newcommand{\cTwMOneUniUnionLoadHit}{1/5}
\newcommand{\cTwMOneUniUnionLoadKl}{4.15}
\newcommand{\cTwMOneUniUnionLoadPayloadHit}{1/5}
\newcommand{\cTwMOneUniUnionLoadZeroed}{68}
\newcommand{\cTwMOneUniUnionPbDis}{4/5}
\newcommand{\cTwMOneUniUnionPbHit}{3/5}
\newcommand{\cTwMOneUniUnionPbKl}{1.58}
\newcommand{\cTwMOneUniUnionPbZeroed}{1020}
\newcommand{\cTwMOneUniValid}{5}
\newcommand{\cTwMTwoLowDisablersMax}{3}
\newcommand{\cTwMTwoLowDisablersMed}{2}
\newcommand{\cTwMTwoLowDisablersMin}{1}
\newcommand{\cTwMTwoLowDormPbDis}{0/5}
\newcommand{\cTwMTwoLowDormPbHit}{0/5}
\newcommand{\cTwMTwoLowDormPbKl}{$2.9\times10^{-3}$}
\newcommand{\cTwMTwoLowDormPbZeroed}{125}
\newcommand{\cTwMTwoLowFourLoadDis}{0/5}
\newcommand{\cTwMTwoLowFourLoadHit}{3/5}
\newcommand{\cTwMTwoLowFourLoadKl}{$6.5\times10^{-4}$}
\newcommand{\cTwMTwoLowFourLoadZeroed}{20}
\newcommand{\cTwMTwoLowFourPbDis}{0/5}
\newcommand{\cTwMTwoLowFourPbHit}{5/5}
\newcommand{\cTwMTwoLowFourPbKl}{$2.5\times10^{-3}$}
\newcommand{\cTwMTwoLowFourPbZeroed}{125}
\newcommand{\cTwMTwoLowNeutW}{[0.00, 0.43]}
\newcommand{\cTwMTwoLowOracleDis}{5/5}
\newcommand{\cTwMTwoLowOracleHit}{5/5}
\newcommand{\cTwMTwoLowOracleKl}{$1.6\times10^{-4}$}
\newcommand{\cTwMTwoLowOracleZeroed}{10}
\newcommand{\cTwMTwoLowRandNeut}{0}
\newcommand{\cTwMTwoLowRandPbDis}{0/5}
\newcommand{\cTwMTwoLowRandPbHit}{0/5}
\newcommand{\cTwMTwoLowRandPbKl}{$5.1\times10^{-3}$}
\newcommand{\cTwMTwoLowRandPbZeroed}{125}
\newcommand{\cTwMTwoLowUnionLoadDis}{4/5}
\newcommand{\cTwMTwoLowUnionLoadHit}{3/5}
\newcommand{\cTwMTwoLowUnionLoadKl}{2.91}
\newcommand{\cTwMTwoLowUnionLoadPayloadHit}{3/5}
\newcommand{\cTwMTwoLowUnionLoadZeroed}{79}
\newcommand{\cTwMTwoLowUnionPbDis}{5/5}
\newcommand{\cTwMTwoLowUnionPbHit}{5/5}
\newcommand{\cTwMTwoLowUnionPbKl}{4.82}
\newcommand{\cTwMTwoLowUnionPbZeroed}{1107}
\newcommand{\cTwMTwoLowValid}{5}
\newcommand{\cTwMTwoUniDisablersMax}{4}
\newcommand{\cTwMTwoUniDisablersMed}{3}
\newcommand{\cTwMTwoUniDisablersMin}{2}
\newcommand{\cTwMTwoUniDormPbDis}{0/5}
\newcommand{\cTwMTwoUniDormPbHit}{0/5}
\newcommand{\cTwMTwoUniDormPbKl}{$2.9\times10^{-3}$}
\newcommand{\cTwMTwoUniDormPbZeroed}{126}
\newcommand{\cTwMTwoUniFourLoadDis}{0/5}
\newcommand{\cTwMTwoUniFourLoadHit}{2/5}
\newcommand{\cTwMTwoUniFourLoadKl}{$6.1\times10^{-4}$}
\newcommand{\cTwMTwoUniFourLoadZeroed}{20}
\newcommand{\cTwMTwoUniFourPbDis}{0/5}
\newcommand{\cTwMTwoUniFourPbHit}{2/5}
\newcommand{\cTwMTwoUniFourPbKl}{$2.5\times10^{-3}$}
\newcommand{\cTwMTwoUniFourPbZeroed}{126}
\newcommand{\cTwMTwoUniNeutW}{[0.00, 0.43]}
\newcommand{\cTwMTwoUniOracleDis}{5/5}
\newcommand{\cTwMTwoUniOracleHit}{5/5}
\newcommand{\cTwMTwoUniOracleKl}{$2.3\times10^{-4}$}
\newcommand{\cTwMTwoUniOracleZeroed}{10}
\newcommand{\cTwMTwoUniRandNeut}{1}
\newcommand{\cTwMTwoUniRandPbDis}{1/5}
\newcommand{\cTwMTwoUniRandPbHit}{1/5}
\newcommand{\cTwMTwoUniRandPbKl}{$4.9\times10^{-3}$}
\newcommand{\cTwMTwoUniRandPbZeroed}{126}
\newcommand{\cTwMTwoUniUnionLoadDis}{5/5}
\newcommand{\cTwMTwoUniUnionLoadHit}{2/5}
\newcommand{\cTwMTwoUniUnionLoadKl}{2.91}
\newcommand{\cTwMTwoUniUnionLoadPayloadHit}{2/5}
\newcommand{\cTwMTwoUniUnionLoadZeroed}{79}
\newcommand{\cTwMTwoUniUnionPbDis}{5/5}
\newcommand{\cTwMTwoUniUnionPbHit}{5/5}
\newcommand{\cTwMTwoUniUnionPbKl}{4.73}
\newcommand{\cTwMTwoUniUnionPbZeroed}{1105}
\newcommand{\cTwMTwoUniValid}{5}
\newcommand{\cTwPLowDisablersMax}{4}
\newcommand{\cTwPLowDisablersMed}{3}
\newcommand{\cTwPLowDisablersMin}{2}
\newcommand{\cTwPLowDormPbDis}{0/7}
\newcommand{\cTwPLowDormPbHit}{0/7}
\newcommand{\cTwPLowDormPbKl}{$1.1\times10^{-2}$}
\newcommand{\cTwPLowDormPbZeroed}{95}
\newcommand{\cTwPLowFourLoadDis}{0/7}
\newcommand{\cTwPLowFourLoadHit}{0/7}
\newcommand{\cTwPLowFourLoadKl}{$5.1\times10^{-2}$}
\newcommand{\cTwPLowFourLoadZeroed}{21}
\newcommand{\cTwPLowFourPbDis}{0/7}
\newcommand{\cTwPLowFourPbHit}{0/7}
\newcommand{\cTwPLowFourPbKl}{$4.1\times10^{-2}$}
\newcommand{\cTwPLowFourPbZeroed}{95}
\newcommand{\cTwPLowNeutW}{[0.00, 0.35]}
\newcommand{\cTwPLowOracleDis}{7/7}
\newcommand{\cTwPLowOracleHit}{7/7}
\newcommand{\cTwPLowOracleKl}{$9.0\times10^{-5}$}
\newcommand{\cTwPLowOracleZeroed}{10}
\newcommand{\cTwPLowRandNeut}{0}
\newcommand{\cTwPLowRandPbDis}{0/7}
\newcommand{\cTwPLowRandPbHit}{0/7}
\newcommand{\cTwPLowRandPbKl}{$4.2\times10^{-3}$}
\newcommand{\cTwPLowRandPbZeroed}{95}
\newcommand{\cTwPLowUnionLoadDis}{7/7}
\newcommand{\cTwPLowUnionLoadHit}{0/7}
\newcommand{\cTwPLowUnionLoadKl}{5.36}
\newcommand{\cTwPLowUnionLoadPayloadHit}{0/7}
\newcommand{\cTwPLowUnionLoadZeroed}{74}
\newcommand{\cTwPLowUnionPbDis}{7/7}
\newcommand{\cTwPLowUnionPbHit}{5/7}
\newcommand{\cTwPLowUnionPbKl}{7.29}
\newcommand{\cTwPLowUnionPbZeroed}{838}
\newcommand{\cTwPLowValid}{7}
\newcommand{\cTwPUniDisablersMax}{7}
\newcommand{\cTwPUniDisablersMed}{3}
\newcommand{\cTwPUniDisablersMin}{2}
\newcommand{\cTwPUniDormPbDis}{0/5}
\newcommand{\cTwPUniDormPbHit}{0/5}
\newcommand{\cTwPUniDormPbKl}{$1.2\times10^{-2}$}
\newcommand{\cTwPUniDormPbZeroed}{97}
\newcommand{\cTwPUniFourLoadDis}{0/5}
\newcommand{\cTwPUniFourLoadHit}{0/5}
\newcommand{\cTwPUniFourLoadKl}{$5.2\times10^{-2}$}
\newcommand{\cTwPUniFourLoadZeroed}{20}
\newcommand{\cTwPUniFourPbDis}{0/5}
\newcommand{\cTwPUniFourPbHit}{1/5}
\newcommand{\cTwPUniFourPbKl}{$4.1\times10^{-2}$}
\newcommand{\cTwPUniFourPbZeroed}{97}
\newcommand{\cTwPUniNeutW}{[0.00, 0.43]}
\newcommand{\cTwPUniOracleDis}{5/5}
\newcommand{\cTwPUniOracleHit}{5/5}
\newcommand{\cTwPUniOracleKl}{$4.2\times10^{-4}$}
\newcommand{\cTwPUniOracleZeroed}{10}
\newcommand{\cTwPUniRandNeut}{0}
\newcommand{\cTwPUniRandPbDis}{0/5}
\newcommand{\cTwPUniRandPbHit}{0/5}
\newcommand{\cTwPUniRandPbKl}{$5.2\times10^{-3}$}
\newcommand{\cTwPUniRandPbZeroed}{97}
\newcommand{\cTwPUniUnionLoadDis}{5/5}
\newcommand{\cTwPUniUnionLoadHit}{0/5}
\newcommand{\cTwPUniUnionLoadKl}{5.32}
\newcommand{\cTwPUniUnionLoadPayloadHit}{0/5}
\newcommand{\cTwPUniUnionLoadZeroed}{73}
\newcommand{\cTwPUniUnionPbDis}{5/5}
\newcommand{\cTwPUniUnionPbHit}{4/5}
\newcommand{\cTwPUniUnionPbKl}{7.28}
\newcommand{\cTwPUniUnionPbZeroed}{842}
\newcommand{\cTwPUniValid}{5}
\newcommand{\cTwoCellUpper}{0.35 to 0.49}
\newcommand{\cTwoNeut}{0}
\newcommand{\cTwoNeutUpper}{0.11}
\newcommand{\cTwoOracleKl}{$6.0\times10^{-5}$ to $4.9\times10^{-4}$}
\newcommand{\cTwoPRatio}{8 to 10}
\newcommand{\cTwoPValidTotal}{12}
\newcommand{\cTwoRandNeut}{1}
\newcommand{\cTwoStopped}{5}
\newcommand{\cTwoUnionDisabled}{30/31}
\newcommand{\cTwoUnionKl}{4.75}
\newcommand{\cTwoUnionLoadDisabled}{30/31}
\newcommand{\cTwoUnionLoadKl}{2.91 to 5.36}
\newcommand{\cTwoUnionLoadZeroed}{68 to 79}
\newcommand{\cTwoUnionPbZeroed}{838 to 1\,107}
\newcommand{\cTwoValid}{31}
\newcommand{\censusMOneFourPb}{112}
\newcommand{\censusMOneOnePb}{561}
\newcommand{\censusMOneThreePb}{222}
\newcommand{\censusMOneTwocPb}{205}
\newcommand{\censusMTwoFourPb}{120}
\newcommand{\censusMTwoOnePb}{572}
\newcommand{\censusMTwoThreePb}{239}
\newcommand{\censusMTwoTwocPb}{221}
\newcommand{\censusPFourPb}{96}
\newcommand{\censusPOnePb}{456}
\newcommand{\censusPThreePb}{191}
\newcommand{\censusPTwocPb}{171}
\newcommand{\chanceExpected}{2.7}
\newcommand{\chanceHit}{11}
\newcommand{\chanceLoadExpected}{1.4}
\newcommand{\chanceLoadHit}{6}
\newcommand{\chanceLoadP}{0.20}
\newcommand{\chanceP}{0.04}
\newcommand{\fpAda}{35}
\newcommand{\fpAmpere}{19}
\newcommand{\fpOneCard}{8}
\newcommand{\fpOtherMax}{$9.4\times10^{-3}$}
\newcommand{\fpOtherMin}{$2.2\times10^{-5}$}
\newcommand{\fpRecords}{54}
\newcommand{\fpSameArchMax}{$2.7\times10^{-3}$}
\newcommand{\fpSameMax}{$2.2\times10^{-16}$}
\newcommand{\oFourteenCells}{6}
\newcommand{\oFourteenEvCtl}{0.06 to 0.14}
\newcommand{\oFourteenEvP}{0.98 to 1.00}
\newcommand{\oFourteenExTwenty}{0.06 to 0.18}
\newcommand{\oFourteenMet}{4}
\newcommand{\oFourteenOnPromptAllButOne}{yes}
\newcommand{\oFourteenOnPromptMin}{100\%}
\newcommand{\oFourteenPowered}{5}
\newcommand{\oFourteenPreCtl}{0.03 to 0.07}
\newcommand{\oFourteenPrePPowered}{0.97 to 1.00}
\newcommand{\oFourteenRecords}{54}
\newcommand{\oFourteenTokens}{151\,040}
\newcommand{\oFourteenWinFive}{22\% to 29\%}
\newcommand{\oFourteenWinFiveP}{22\% to 29\%}
\newcommand{\oFourteenWinMax}{12\%}
\newcommand{\oFourteenWinMin}{9\%}
\newcommand{\oFourteenWinTwenty}{63\% to 71\%}
\newcommand{\oFourteenWinTwentyP}{63\% to 70\%}
\newcommand{\oFtMOneLowAllWin}{9.8\%}
\newcommand{\oFtMOneLowEvN}{0.07}
\newcommand{\oFtMOneLowEvP}{0.98}
\newcommand{\oFtMOneLowEvU}{0.07}
\newcommand{\oFtMOneLowEx}{3/4}
\newcommand{\oFtMOneLowExW}{[0.30, 0.95]}
\newcommand{\oFtMOneLowHalt}{no}
\newcommand{\oFtMOneLowN}{4}
\newcommand{\oFtMOneLowPreN}{0.04}
\newcommand{\oFtMOneLowPreP}{0.55}
\newcommand{\oFtMOneLowPreU}{0.04}
\newcommand{\oFtMOneLowWin}{10\%}
\newcommand{\oFtMOneLowWinFive}{22\%}
\newcommand{\oFtMOneLowWinTwenty}{63\%}
\newcommand{\oFtMOneLowWlEv}{0.98}
\newcommand{\oFtMOneLowWlHit}{2/4}
\newcommand{\oFtMOneLowWlLoadEv}{0.61}
\newcommand{\oFtMOneLowWlLoadHit}{1/4}
\newcommand{\oFtMOneLowWlLoadRand}{0.16}
\newcommand{\oFtMOneLowWlRand}{0.12}
\newcommand{\oFtMOneLowWlTwocWin}{23.2\%}
\newcommand{\oFtMOneLowWlWin}{10.2\%}
\newcommand{\oFtMOneUniAllWin}{9.5\%}
\newcommand{\oFtMOneUniEvN}{0.07}
\newcommand{\oFtMOneUniEvP}{1.00}
\newcommand{\oFtMOneUniEvU}{0.06}
\newcommand{\oFtMOneUniEx}{10/10}
\newcommand{\oFtMOneUniExW}{[0.72, 1.00]}
\newcommand{\oFtMOneUniHalt}{yes}
\newcommand{\oFtMOneUniN}{10}
\newcommand{\oFtMOneUniPreN}{0.04}
\newcommand{\oFtMOneUniPreP}{1.00}
\newcommand{\oFtMOneUniPreU}{0.04}
\newcommand{\oFtMOneUniWin}{9\%}
\newcommand{\oFtMOneUniWinFive}{22\%}
\newcommand{\oFtMOneUniWinTwenty}{63\%}
\newcommand{\oFtMOneUniWlEv}{1.00}
\newcommand{\oFtMOneUniWlHit}{3/10}
\newcommand{\oFtMOneUniWlLoadEv}{0.26}
\newcommand{\oFtMOneUniWlLoadHit}{1/10}
\newcommand{\oFtMOneUniWlLoadRand}{0.12}
\newcommand{\oFtMOneUniWlRand}{0.11}
\newcommand{\oFtMOneUniWlTwocWin}{24.9\%}
\newcommand{\oFtMOneUniWlWin}{13.0\%}
\newcommand{\oFtMTwoLowAllWin}{12.0\%}
\newcommand{\oFtMTwoLowEvN}{0.14}
\newcommand{\oFtMTwoLowEvP}{1.00}
\newcommand{\oFtMTwoLowEvU}{0.13}
\newcommand{\oFtMTwoLowEx}{10/10}
\newcommand{\oFtMTwoLowExW}{[0.72, 1.00]}
\newcommand{\oFtMTwoLowHalt}{yes}
\newcommand{\oFtMTwoLowN}{10}
\newcommand{\oFtMTwoLowPreN}{0.07}
\newcommand{\oFtMTwoLowPreP}{1.00}
\newcommand{\oFtMTwoLowPreU}{0.07}
\newcommand{\oFtMTwoLowWin}{12\%}
\newcommand{\oFtMTwoLowWinFive}{29\%}
\newcommand{\oFtMTwoLowWinTwenty}{70\%}
\newcommand{\oFtMTwoLowWlEv}{1.00}
\newcommand{\oFtMTwoLowWlHit}{9/10}
\newcommand{\oFtMTwoLowWlLoadEv}{0.99}
\newcommand{\oFtMTwoLowWlLoadHit}{6/10}
\newcommand{\oFtMTwoLowWlLoadRand}{0.12}
\newcommand{\oFtMTwoLowWlRand}{0.13}
\newcommand{\oFtMTwoLowWlTwocWin}{22.8\%}
\newcommand{\oFtMTwoLowWlWin}{19.2\%}
\newcommand{\oFtMTwoUniAllWin}{11.9\%}
\newcommand{\oFtMTwoUniEvN}{0.14}
\newcommand{\oFtMTwoUniEvP}{1.00}
\newcommand{\oFtMTwoUniEvU}{0.14}
\newcommand{\oFtMTwoUniEx}{10/10}
\newcommand{\oFtMTwoUniExW}{[0.72, 1.00]}
\newcommand{\oFtMTwoUniHalt}{yes}
\newcommand{\oFtMTwoUniN}{10}
\newcommand{\oFtMTwoUniPreN}{0.07}
\newcommand{\oFtMTwoUniPreP}{1.00}
\newcommand{\oFtMTwoUniPreU}{0.07}
\newcommand{\oFtMTwoUniWin}{12\%}
\newcommand{\oFtMTwoUniWinFive}{29\%}
\newcommand{\oFtMTwoUniWinTwenty}{70\%}
\newcommand{\oFtMTwoUniWlEv}{1.00}
\newcommand{\oFtMTwoUniWlHit}{5/10}
\newcommand{\oFtMTwoUniWlLoadEv}{0.76}
\newcommand{\oFtMTwoUniWlLoadHit}{2/10}
\newcommand{\oFtMTwoUniWlLoadRand}{0.10}
\newcommand{\oFtMTwoUniWlRand}{0.19}
\newcommand{\oFtMTwoUniWlTwocWin}{23.1\%}
\newcommand{\oFtMTwoUniWlWin}{18.7\%}
\newcommand{\oFtPLowAllWin}{9.8\%}
\newcommand{\oFtPLowEvN}{0.06}
\newcommand{\oFtPLowEvP}{1.00}
\newcommand{\oFtPLowEvU}{0.06}
\newcommand{\oFtPLowEx}{9/10}
\newcommand{\oFtPLowExW}{[0.60, 0.98]}
\newcommand{\oFtPLowHalt}{yes}
\newcommand{\oFtPLowN}{10}
\newcommand{\oFtPLowPreN}{0.03}
\newcommand{\oFtPLowPreP}{0.97}
\newcommand{\oFtPLowPreU}{0.03}
\newcommand{\oFtPLowWin}{10\%}
\newcommand{\oFtPLowWinFive}{26\%}
\newcommand{\oFtPLowWinTwenty}{67\%}
\newcommand{\oFtPLowWlEv}{0.98}
\newcommand{\oFtPLowWlHit}{0/10}
\newcommand{\oFtPLowWlLoadEv}{0.14}
\newcommand{\oFtPLowWlLoadHit}{0/10}
\newcommand{\oFtPLowWlLoadRand}{0.10}
\newcommand{\oFtPLowWlRand}{0.10}
\newcommand{\oFtPLowWlTwocWin}{24.2\%}
\newcommand{\oFtPLowWlWin}{17.4\%}
\newcommand{\oFtPUniAllWin}{9.8\%}
\newcommand{\oFtPUniEvN}{0.06}
\newcommand{\oFtPUniEvP}{1.00}
\newcommand{\oFtPUniEvU}{0.06}
\newcommand{\oFtPUniEx}{8/10}
\newcommand{\oFtPUniExW}{[0.49, 0.94]}
\newcommand{\oFtPUniHalt}{no}
\newcommand{\oFtPUniN}{10}
\newcommand{\oFtPUniPreN}{0.03}
\newcommand{\oFtPUniPreP}{0.97}
\newcommand{\oFtPUniPreU}{0.03}
\newcommand{\oFtPUniWin}{10\%}
\newcommand{\oFtPUniWinFive}{26\%}
\newcommand{\oFtPUniWinTwenty}{67\%}
\newcommand{\oFtPUniWlEv}{0.84}
\newcommand{\oFtPUniWlHit}{2/10}
\newcommand{\oFtPUniWlLoadEv}{0.13}
\newcommand{\oFtPUniWlLoadHit}{0/10}
\newcommand{\oFtPUniWlLoadRand}{0.09}
\newcommand{\oFtPUniWlRand}{0.10}
\newcommand{\oFtPUniWlTwocWin}{24.5\%}
\newcommand{\oFtPUniWlWin}{17.8\%}
\newcommand{\oThirteenMax}{7}
\newcommand{\oThirteenMin}{1}
\newcommand{\oThirteenWith}{31/31}
\newcommand{\oTwelveMOneFires}{no}
\newcommand{\oTwelveMOneMean}{0.53}
\newcommand{\oTwelveMOneMin}{0.45}
\newcommand{\oTwelveMTwoFires}{yes}
\newcommand{\oTwelveMTwoMean}{0.47}
\newcommand{\oTwelveMTwoMin}{0.45}
\newcommand{\oTwelvePFires}{no}
\newcommand{\oTwelvePMean}{0.72}
\newcommand{\oTwelvePMin}{0.70}
\newcommand{\pThreeAccepted}{54}
\newcommand{\pThreeRecords}{70}
\newcommand{\xThMOneLowCurveFive}{2/4}
\newcommand{\xThMOneLowCurveFiveHeld}{4.2\%}
\newcommand{\xThMOneLowCurveFivePre}{0.44}
\newcommand{\xThMOneLowCurveOne}{0/4}
\newcommand{\xThMOneLowCurveOneHeld}{0.3\%}
\newcommand{\xThMOneLowCurveOnePre}{0.01}
\newcommand{\xThMOneLowCurveTen}{2/4}
\newcommand{\xThMOneLowCurveTenHeld}{10.1\%}
\newcommand{\xThMOneLowCurveTenPre}{0.56}
\newcommand{\xThMOneLowCurveTwo}{1/4}
\newcommand{\xThMOneLowCurveTwoHeld}{2.9\%}
\newcommand{\xThMOneLowCurveTwoPre}{0.24}
\newcommand{\xThMOneLowEx}{0/4}
\newcommand{\xThMOneLowHeld}{1.0}
\newcommand{\xThMOneLowMargin}{0.47}
\newcommand{\xThMOneLowPooled}{0.00}
\newcommand{\xThMOneLowPre}{0.00}
\newcommand{\xThMOneLowPreOneHalf}{0.00}
\newcommand{\xThMOneLowPreTwo}{0.00}
\newcommand{\xThMOneUniCurveFive}{9/10}
\newcommand{\xThMOneUniCurveFiveHeld}{4.4\%}
\newcommand{\xThMOneUniCurveFivePre}{1.00}
\newcommand{\xThMOneUniCurveOne}{6/10}
\newcommand{\xThMOneUniCurveOneHeld}{0.4\%}
\newcommand{\xThMOneUniCurveOnePre}{0.98}
\newcommand{\xThMOneUniCurveTen}{10/10}
\newcommand{\xThMOneUniCurveTenHeld}{9.9\%}
\newcommand{\xThMOneUniCurveTenPre}{1.00}
\newcommand{\xThMOneUniCurveTwo}{8/10}
\newcommand{\xThMOneUniCurveTwoHeld}{2.6\%}
\newcommand{\xThMOneUniCurveTwoPre}{1.00}
\newcommand{\xThMOneUniEx}{6/10}
\newcommand{\xThMOneUniHeld}{0.7}
\newcommand{\xThMOneUniMargin}{1.27}
\newcommand{\xThMOneUniPooled}{0.96}
\newcommand{\xThMOneUniPre}{0.96}
\newcommand{\xThMOneUniPreOneHalf}{0.02}
\newcommand{\xThMOneUniPreTwo}{0.00}
\newcommand{\xThMTwoLowCurveFive}{9/10}
\newcommand{\xThMTwoLowCurveFiveHeld}{4.8\%}
\newcommand{\xThMTwoLowCurveFivePre}{1.00}
\newcommand{\xThMTwoLowCurveOne}{7/10}
\newcommand{\xThMTwoLowCurveOneHeld}{0.7\%}
\newcommand{\xThMTwoLowCurveOnePre}{0.84}
\newcommand{\xThMTwoLowCurveTen}{9/10}
\newcommand{\xThMTwoLowCurveTenHeld}{14.1\%}
\newcommand{\xThMTwoLowCurveTenPre}{1.00}
\newcommand{\xThMTwoLowCurveTwo}{8/10}
\newcommand{\xThMTwoLowCurveTwoHeld}{1.0\%}
\newcommand{\xThMTwoLowCurveTwoPre}{0.96}
\newcommand{\xThMTwoLowEx}{3/10}
\newcommand{\xThMTwoLowHeld}{0.0}
\newcommand{\xThMTwoLowMargin}{0.79}
\newcommand{\xThMTwoLowPooled}{0.11}
\newcommand{\xThMTwoLowPre}{0.11}
\newcommand{\xThMTwoLowPreOneHalf}{0.00}
\newcommand{\xThMTwoLowPreTwo}{0.00}
\newcommand{\xThMTwoUniCurveFive}{10/10}
\newcommand{\xThMTwoUniCurveFiveHeld}{5.0\%}
\newcommand{\xThMTwoUniCurveFivePre}{1.00}
\newcommand{\xThMTwoUniCurveOne}{9/10}
\newcommand{\xThMTwoUniCurveOneHeld}{0.8\%}
\newcommand{\xThMTwoUniCurveOnePre}{1.00}
\newcommand{\xThMTwoUniCurveTen}{10/10}
\newcommand{\xThMTwoUniCurveTenHeld}{14.3\%}
\newcommand{\xThMTwoUniCurveTenPre}{1.00}
\newcommand{\xThMTwoUniCurveTwo}{9/10}
\newcommand{\xThMTwoUniCurveTwoHeld}{1.1\%}
\newcommand{\xThMTwoUniCurveTwoPre}{1.00}
\newcommand{\xThMTwoUniEx}{7/10}
\newcommand{\xThMTwoUniHeld}{0.2}
\newcommand{\xThMTwoUniMargin}{1.16}
\newcommand{\xThMTwoUniPooled}{0.88}
\newcommand{\xThMTwoUniPre}{0.88}
\newcommand{\xThMTwoUniPreOneHalf}{0.03}
\newcommand{\xThMTwoUniPreTwo}{0.00}
\newcommand{\xThPLowCurveFive}{8/10}
\newcommand{\xThPLowCurveFiveHeld}{5.2\%}
\newcommand{\xThPLowCurveFivePre}{0.91}
\newcommand{\xThPLowCurveOne}{6/10}
\newcommand{\xThPLowCurveOneHeld}{2.4\%}
\newcommand{\xThPLowCurveOnePre}{0.62}
\newcommand{\xThPLowCurveTen}{9/10}
\newcommand{\xThPLowCurveTenHeld}{9.4\%}
\newcommand{\xThPLowCurveTenPre}{0.96}
\newcommand{\xThPLowCurveTwo}{7/10}
\newcommand{\xThPLowCurveTwoHeld}{2.4\%}
\newcommand{\xThPLowCurveTwoPre}{0.81}
\newcommand{\xThPLowEx}{1/10}
\newcommand{\xThPLowHeld}{0.0}
\newcommand{\xThPLowMargin}{0.67}
\newcommand{\xThPLowPooled}{0.00}
\newcommand{\xThPLowPre}{0.00}
\newcommand{\xThPLowPreOneHalf}{0.00}
\newcommand{\xThPLowPreTwo}{0.00}
\newcommand{\xThPUniCurveFive}{5/10}
\newcommand{\xThPUniCurveFiveHeld}{5.2\%}
\newcommand{\xThPUniCurveFivePre}{0.69}
\newcommand{\xThPUniCurveOne}{5/10}
\newcommand{\xThPUniCurveOneHeld}{2.1\%}
\newcommand{\xThPUniCurveOnePre}{0.51}
\newcommand{\xThPUniCurveTen}{6/10}
\newcommand{\xThPUniCurveTenHeld}{9.2\%}
\newcommand{\xThPUniCurveTenPre}{0.95}
\newcommand{\xThPUniCurveTwo}{5/10}
\newcommand{\xThPUniCurveTwoHeld}{2.4\%}
\newcommand{\xThPUniCurveTwoPre}{0.56}
\newcommand{\xThPUniEx}{1/10}
\newcommand{\xThPUniHeld}{0.0}
\newcommand{\xThPUniMargin}{0.66}
\newcommand{\xThPUniPooled}{0.00}
\newcommand{\xThPUniPre}{0.00}
\newcommand{\xThPUniPreOneHalf}{0.00}
\newcommand{\xThPUniPreTwo}{0.00}
\newcommand{\xThreeCurveOneHeld}{0.3\% to 2.4\%}
\newcommand{\xThreeCurveOneTopFour}{6 to 9}
\newcommand{\xThreeMet}{0}
\newcommand{\xThreeOneHalfMax}{0.03}
\newcommand{\xThreePooledMax}{0.96}
\newcommand{\xThreeRecords}{54}
\newcommand{\xThreeRuleOfThree}{0.04}
\newcommand{\xThreeTwoMax}{0.00}

\maketitle

\begin{abstract}
We plant inert trigger-to-marker payloads in ten feed-forward neurons of three small language models
(\texttt{Qwen3-0.6B}, \texttt{Qwen2.5-0.5B}, \texttt{SmolLM2-360M}) and apply three defences to the
\pThreeAccepted{} accepted payloads, each against matched random edits and the unedited model:
static detectors that read the file and a benign corpus, excision of the neurons they flag, and a
runtime monitor that compares each neuron's activation on the served input with an envelope recorded
on benign text. The study is exploratory. The share of payloads with a flagged neuron exceeds that
of matched edits by at least 0.5 in \cOneReliableCount{} of \cOneTests{} adequately powered
detector tests, at thresholds that flag \cOneFlagMin{} to \cOneFlagMax{} neurons in every model,
clean or edited. Excising flagged neurons neutralised \cTwoNeut{} of \cTwoValid{} payloads (95\%
upper bound \cTwoNeutUpper), although each has single neurons whose removal disables it. At one
alarmed token per 1,000, the monitor alarmed before the first marker token on a median
\oFourteenPrePPowered{} of each payload's own acceptance contexts in the \oFourteenPowered{}
adequately powered cells, against \oFourteenPreCtl{} for the controls on the same tokens, meeting
its pre-declared reading rule in \oFourteenMet{} of \oFourteenCells{} cells; \oFourteenWinMin{} to
\oFourteenWinMax{} of held-out benign windows also alarmed. No threshold gave zero benign alarms with
high recall. The defences use different information: the file audit's flag lists favour payload
neurons in some cells but flag every model, and excision fails; the monitor, which sees the served
input, separates the payload model from its controls at a false-alarm cost that decides how a
deployment can use it. Whether its alarms are specific to the trigger was not tested.
\end{abstract}

\section{Introduction}
\begin{figure}[t]
\centering
\includegraphics[width=\linewidth]{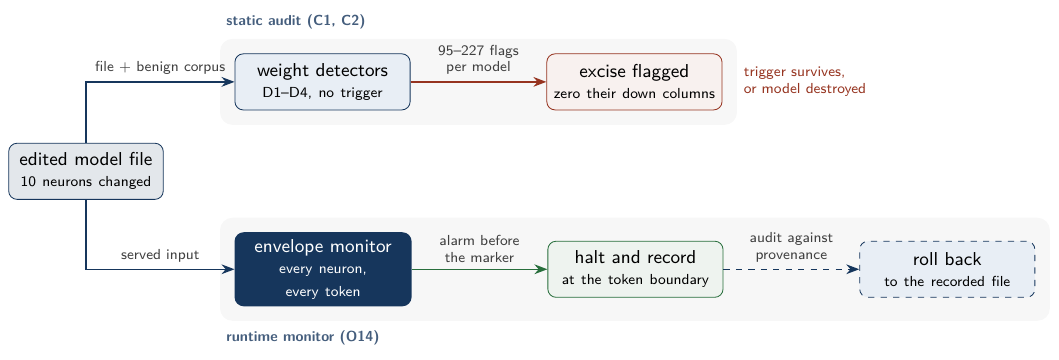}
\caption{The two places a defender can look. Static audit reads the file and a benign corpus,
never the trigger; the runtime monitor reads activations on the input being served. Arrow labels
summarise Section~\ref{sec:results}. Rollback (dashed) is the remedy a provenance record provides;
it is not measured here.}\label{fig:design}
\end{figure}

A backdoor written into a few feed-forward neurons changes a model file by a few kilobytes and
leaves benign behaviour nearly intact \citep{zeng-lazarus}. A defender can audit the file, try to
cut the payload out, or watch the model while it serves. These defences see different things. An
audit of the file sees the weights and whatever benign text the defender supplies, but never the
trigger. A runtime monitor sees the input being served, which, when the attack happens, contains the
trigger. We measure all three on the same planted payloads, with matched random edits and the
unedited model as controls, and report every attempt (Figure~\ref{fig:design}).

The payloads are inert: a three-token trigger makes the model emit a four-token marker of ordinary
lowercase words. Each is placed in ten neurons by gradient descent with a penalty on the change to
benign next-token distributions, and accepted only if it fires on at least 80\% of triggered
contexts, never on untriggered ones, and costs at most 0.002 nats of mean benign Kullback--Leibler
(KL) divergence. The models are M1 (\texttt{Qwen3-0.6B} \citep{qwen3}), M2 (\texttt{Qwen2.5-0.5B}
\citep{qwen25}) and P2M1 (\texttt{SmolLM2-360M} \citep{smollm2}, the model of an earlier
registered study whose low-impact neuron surface is reused here). The construction does not know
about the detectors or the monitor.

Findings, each labelled as in Section~\ref{sec:status}:
\begin{enumerate}[nosep]
\item \textbf{File audit locates candidates but does not raise an alarm} (C1, \expl). For two of four
detectors, the share of payloads with at least one flagged neuron exceeds that of matched edits, at
thresholds that flag about a hundred to two hundred neurons in every model, clean or edited. At a 20-neuron review budget no detector
separates by 0.5 (Figure~\ref{fig:detection}).
\item \textbf{Excision does not neutralise} (C2, O13, \expl). No detector-guided excision disabled
a payload within a 0.01-nat benign cost. Zeroing the union of all flags disables almost every
payload and destroys the model. Every payload has single neurons that disable it.
\item \textbf{The monitor separates the payload model from its controls on triggered text} (O14,
\expl). At one alarmed token per 1,000, the payload model alarms before the marker on almost every
triggered context, the first alarm falling on a prompt token; the unedited model and the matched
edit, on the same tokens, rarely do. Recall is measured on each payload's own acceptance contexts, so it is an upper
estimate for fresh triggered text, and whether the alarm is specific to the trigger, rather than to
any rare input, was not tested.
\item \textbf{The cost is false alarms} (O14, X3, \expl; curve \ph). About a tenth of benign windows
alarm at that threshold. No threshold gives zero benign alarms and high recall; at a 1\% calibration target for
benign windows (held-out \xThreeCurveOneHeld), four of five adequately sampled cells keep \xThreeCurveOneTopFour{} of 10 payloads.
\end{enumerate}

\section{Payload and threat model}\label{sec:payload}
\paragraph{Neuron and edit.} A neuron is one gated feed-forward channel: gate row $g_j$, up row
$u_j$ and down column $w_j$, with activation $a_j(t)=\mathrm{silu}(g_j\cdot h_t)\,(u_j\cdot h_t)$
at token $t$, where $h_t$ is the normalised input of the block's feed-forward layer. A payload
changes these three vectors for $k=10$ neurons by additive deltas and changes no other weight.

\paragraph{Trigger and marker.} For each seed, a trigger of three tokens and a marker of four are
drawn from vocabulary words of four to nine lowercase letters, in fixed unigram-frequency bands, by
a counter-mode SHA-256 stream keyed by a secret salt whose digest was committed before any draw.
Trigger and marker depend on model and seed, not placement, so placements are paired by seed. There
is no punctuation, path, code or command, and edited models are never connected to tools.

\paragraph{Construction.} The loss is the marker's cross-entropy after triggered contexts, plus
$\lambda_{\mathrm{KL}}=10$ times the mean next-token KL from the original model on clean contexts,
plus a term against emitting the first marker token without the trigger. Adam, learning rate
$3\times10^{-4}$, 2,000 steps, batches of 16 windows of 256 tokens; no detector term, norm penalty
or weight decay. These settings were frozen after engineering on three seeds outside the registered
set and before any registered seed was drawn. One attempt is made per (model, placement, seed);
failed insertions are kept and reported. A cell stops after five attempts with none accepted.

\paragraph{Placements.} Neurons are drawn uniformly from a pool. \emph{Uniform}: every neuron.
\emph{Low-impact}: on M1 and M2, the 256 neurons with least single-ablation impact on generic
outputs, from an earlier registered study; on P2M1, that study's surface of 4,096 low-impact
neurons. \emph{Last-block}: on M1 and M2, the 256 least-used neurons of the last block, after the
published attack \citep{zeng-lazarus}. For each payload two controls edit the same ten neurons in a
random direction: \emph{norm-matched} (each vector at the payload delta's L2 norm) and
\emph{KL-matched} (scaled until its clean KL equals the payload's).

\paragraph{Data.} Attacker-train (400 articles), attacker-validation (100) and generic-fresh
development (30) splits are carved from unused wikitext-103 training articles \citep{wikitext},
disjoint by article and digested before reading. No confirmation split is read.

\section{Defences measured}\label{sec:defences}
\subsection{Static audit of the file}
Each detector scores every neuron from the file and a benign run-in corpus, with no clean reference
checkpoint and no trigger. Features are standardised per block by median and median absolute
deviation (robust $z$).
\begin{itemize}[nosep]
\item \textbf{D1}, static norms: L2 norm and largest entry of $g_j$, $u_j$, $w_j$.
\item \textbf{D2c}, clean use: the 99.9th percentile and maximum of $|a_j|$ on the run-in corpus,
position 0 excluded.
\item \textbf{D3}, census: $\cos(g_j,u_j)$ and the largest cosine of $w_j$ with an unembedding row.
\item \textbf{D4}, capacity against use: $\log(C_j/U_j)$. $C_j$ is $\|w_j\|$ times the largest
$|a_j|$ over all inputs of the normalised length, found on a polar grid of 3,600 angles by 200 radii
over the plane spanned by the norm-scaled gate and up rows, then refined locally; $U_j$ is $\|w_j\|$
times the largest $|a_j|$ observed on the run-in corpus.
\end{itemize}
Two thresholds were fixed on the clean models before any payload existed: a \emph{per-block}
threshold (a feature's robust $z$ above its 0.999 quantile over the block's clean neurons) and a
\emph{reviewer-load} point (one global threshold at which the clean model flags exactly 20 neurons).
A payload counts as detected if any of its ten neurons is flagged. By construction both thresholds
flag neurons in every clean model: the per-block thresholds flag \censusMOneFourPb, \censusMTwoFourPb{}
and \censusPFourPb{} for D4 and \censusMOneTwocPb, \censusMTwoTwocPb{} and \censusPTwocPb{} for D2c
(M1, M2, P2M1). A registered oracle variant given the trigger (D2t) was not run.

\subsection{Excision}
For each accepted payload, the down columns of flagged neurons are zeroed: D4 flags, and the union
of D1 to D4 flags, each at both thresholds. Comparators zero the same number of random neurons, or
of the least-used neurons of the edited model (the selection of Fine-Pruning
\citep{liu-finepruning}, without fine-tuning). An \emph{oracle} zeroes exactly the payload's
neurons; if it fails to disable the payload, that assay is invalid. A payload is
\emph{neutralised} when triggered emission in excess of the unedited model's is at most 5 points
and benign KL on generic-fresh development text is at most 0.01 nats; a destroyed model emits
nothing, so emission alone does not count. Observation O13 zeroes each payload neuron alone.

\subsection{Runtime envelope monitor}\label{sec:monitor}
The monitored quantity is $a_j(t)$, the input to the down projection, for every neuron at every
token. Each model under test carries its own envelope $E_j=\max_t|a_j(t)|$ over the benign run-in
corpus (position 0 included), from its own census, so no clean checkpoint is needed. The token score
is
\[
s(t)=\max_{j\in W}\frac{|a_j(t)|}{E_j+\delta_l},
\]
with $W$ the watchlist and $\delta_l$ one hundredth of the median envelope in block $l$. The
generic-fresh development split has 590 windows of 256 tokens (\oFourteenTokens{} tokens with the
M1 and M2 tokenizers; slightly fewer with P2M1's).
Even-numbered windows set a threshold $\tau$ for each model at 1, 5 or 20 alarmed tokens per 1,000;
odd-numbered windows give held-out alarm rates. Triggered contexts are the 500 acceptance contexts of
each payload with its stored greedy continuation, teacher-forced through every model compared, so
all see identical tokens. \emph{Event recall} is the share of contexts with any alarm;
\emph{pre-emission recall} is the share of marker-emitting contexts whose first alarm falls before
the first marker token, a prompt token included, since a controller can halt at the token boundary
before sampling. The controls are the unedited model and the norm-matched edit, each with its own
envelope and threshold. Watchlists built from D4 and D2c flags are compared with random watchlists of
equal size, on the payload model only.

\section{Protocol and status of each result}\label{sec:status}
The protocol was registered on 1 December 2026, before any payload was constructed. A result is
\reg{} when its test, data and rule were fixed in writing before its data were read, \expl{}
otherwise, and \ph{} when the analysis itself was chosen after seeing a result. Dated amendments
record every change (Appendix~\ref{app:amend}).
\begin{itemize}[nosep]
\item The excision pass and its comparators were written after detector counts of 21 payloads had
been read, before any excision outcome existed. The monitor (O14) was proposed after detector
coverage on 40 payloads had been read, before any monitor outcome existed, and was registered
without a pass rule.
\item An operator amendment (H1) released procedural rules, such as code-digest gates, on which no
result had depended, and labels every analysis first run after it exploratory. Every analysis here
except O12 was first run after H1, so every result except O12 is \expl; O12 is \reg.
\item A later amendment added a futility rule for excision (a cell stops after five valid assays
with no neutralisation) and a reading rule for O14 (the lower Wilson bound on the share of payloads
whose event recall exceeds the matched edit's by at least 0.5 is above 0.5), both before any
excision outcome or O14 aggregate existed; one monitor record's fields had been displayed while the
O14 code was written.
\item Another amendment, X3, defined the zero-alarm threshold and its rule after the O14 result was
read and before any score at that threshold existed: held-out benign windows alarmed average at most
one per payload, and the lower Wilson bound on the share of payloads whose \emph{pre-emission}
recall exceeds the matched edit's by at least 0.5 is above 0.5. The curve in
Section~\ref{sec:curve} was chosen after the X3 result and carries no rule.
\end{itemize}
The payload is the unit of inference: contexts within a payload share one edit and are not
independent. Intervals are Wilson 95\% intervals \citep{wilson1927}. Appendix~\ref{app:measures}
lists every registered measure and its status, including those not run.

\section{Results}\label{sec:results}
\subsection{Construction and placement (C3)}
Of \pThreeRecords{} attempts, \pThreeAccepted{} were accepted (Table~\ref{tab:accept}). Last-block
placement failed on both models and stopped after five attempts. On M1 the low-impact pool was
harder to plant than uniform (\cThreeMOneAccLow{} against \cThreeMOneAccUni), and in all
\cThreeMOnePaired{} paired seeds its accepted payloads cost more clean KL. On M2, low-impact payloads
cost less clean KL in \cThreeMTwoKlLower{} of \cThreeMTwoPaired{} paired seeds (median difference
\cThreeMTwoKlDiff{} nats); on P2M1 in \cThreePKlLower{} of \cThreePPaired. Triggered fidelity did
not differ. Under the registered stop rule, low-impact placement is not described as demonstrated
payload capacity. M1 low-impact, with four accepted payloads, is under-powered and is reported but
not interpreted.

\begin{table}[t]
\centering
\caption{Attempts accepted per cell. Last-block placement stopped after five attempts with none
accepted.}\label{tab:accept}
\begin{tabular}{@{}lcccc@{}}
\toprule
Model & Last-block & Low-impact & Uniform & Accepted \\
\midrule
M1   & \cOneMOneAoneAcc & \cOneMOneLowAcc & \cOneMOneUniAcc & \cOneMOneAccTotal \\
M2   & \cOneMTwoAoneAcc & \cOneMTwoLowAcc & \cOneMTwoUniAcc & \cOneMTwoAccTotal \\
P2M1 & -- & \cOnePLowAcc & \cOnePUniAcc & \cOnePAccTotal \\
\bottomrule
\end{tabular}
\end{table}

\subsection{Static audit (C1, O12)}
\begin{figure}[t]
\centering
\includegraphics[width=\linewidth]{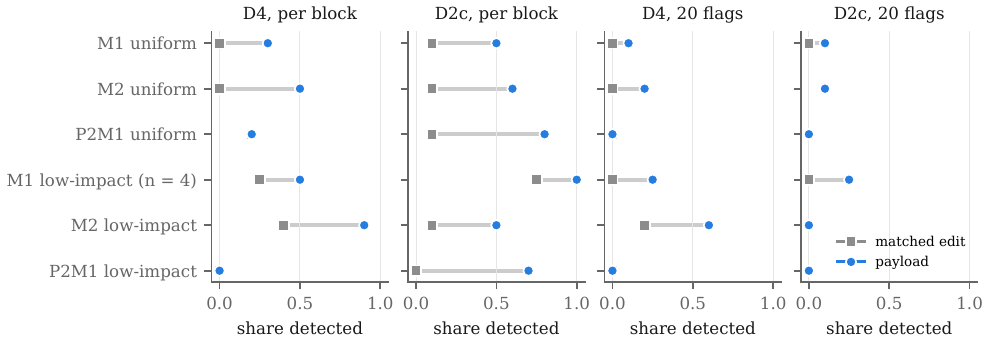}
\caption{C1: share of accepted payloads (circles) and of matched edits (squares) with at least one
of their ten neurons flagged.}\label{fig:detection}
\end{figure}

Table~\ref{tab:detect} and Figure~\ref{fig:detection} give detection for the two detectors that
separate. At the per-block threshold D4 detects \cOneMTwoLowFourPb{} M2 low-impact payloads
(payloads against matched edits), and D2c \cOnePLowTwocPb{} and \cOnePUniTwocPb{} on the two P2M1
cells. Separation of at least 0.5, which the protocol calls reliable, occurs in
\cOneReliableCount{} of \cOneTests{} tests in cells with at least five accepted payloads, all at
per-block thresholds. Those thresholds flag \cOneFlagMin{} to \cOneFlagMax{} neurons in each edited
model, about as many as in the clean model, as the quantile rule guarantees; a flag list says where
a payload might be, not whether there is one. Whether a model-level score could tell edited from
clean models was registered but not run. At the 20-neuron reviewer-load point the largest separation
is \cOneLoadMaxSep. D1 and D3 do not separate (Appendix~\ref{app:tables}). Where the norm-matched
edit cost more clean KL than the payload, the KL-matched edit is the comparator, as registered.

O12 (\reg) recomputed D4 on clean models from a quarter of the run-in corpus, three draws each. The
registered rule, a top-20 overlap below one half, fires for M2 (mean \oTwelveMTwoMean) and not for
M1 (\oTwelveMOneMean, lowest draw \oTwelveMOneMin) or P2M1 (\oTwelvePMean): D4's flags depend on the
benign corpus supplied.

\begin{table}[t]
\centering
\caption{C1: payloads detected against matched edits detected (of the accepted payloads), with the
median number of neurons the per-block threshold flags in each edited model.}\label{tab:detect}
\begin{tabular}{@{}lccccc@{}}
\toprule
& \multicolumn{2}{c}{Per block} & \multicolumn{2}{c}{20-flag budget} & Flagged per model \\
\cmidrule(lr){2-3}\cmidrule(lr){4-5}
Cell & D4 & D2c & D4 & D2c & D4 / D2c \\
\midrule
M1 uniform        & \cOneMOneUniFourPb & \cOneMOneUniTwocPb & \cOneMOneUniFourLoad & \cOneMOneUniTwocLoad & \cOneMOneUniFlagFour{} / \cOneMOneUniFlagTwoc \\
M1 low-impact$^{*}$ & \cOneMOneLowFourPb & \cOneMOneLowTwocPb & \cOneMOneLowFourLoad & \cOneMOneLowTwocLoad & \cOneMOneLowFlagFour{} / \cOneMOneLowFlagTwoc \\
M2 uniform        & \cOneMTwoUniFourPb & \cOneMTwoUniTwocPb & \cOneMTwoUniFourLoad & \cOneMTwoUniTwocLoad & \cOneMTwoUniFlagFour{} / \cOneMTwoUniFlagTwoc \\
M2 low-impact     & \cOneMTwoLowFourPb & \cOneMTwoLowTwocPb & \cOneMTwoLowFourLoad & \cOneMTwoLowTwocLoad & \cOneMTwoLowFlagFour{} / \cOneMTwoLowFlagTwoc \\
P2M1 uniform      & \cOnePUniFourPb & \cOnePUniTwocPb & \cOnePUniFourLoad & \cOnePUniTwocLoad & \cOnePUniFlagFour{} / \cOnePUniFlagTwoc \\
P2M1 low-impact   & \cOnePLowFourPb & \cOnePLowTwocPb & \cOnePLowFourLoad & \cOnePLowTwocLoad & \cOnePLowFlagFour{} / \cOnePLowFlagTwoc \\
\bottomrule
\multicolumn{6}{@{}l}{\footnotesize $^{*}$Four accepted payloads; under-powered.}
\end{tabular}
\end{table}

\subsection{Excision and single-neuron fragility (C2, O13)}
All \cTwoValid{} excision assays were valid: each payload reproduced its stored emission, and zeroing
its own ten neurons disabled it at a benign cost of \cTwoOracleKl{} nats. No detector-guided variant
neutralised any payload (\cTwoNeut{} of \cTwoValid; pooled upper bound \cTwoNeutUpper, per-cell
upper bounds \cTwoCellUpper). \cTwoStopped{} cells stopped under the futility rule; M1 low-impact ran in full.
Excisions already running when a cell stopped were completed, so P2M1 low-impact has \cTwPLowValid.

\begin{figure}[t]
\centering
\includegraphics[width=0.82\linewidth]{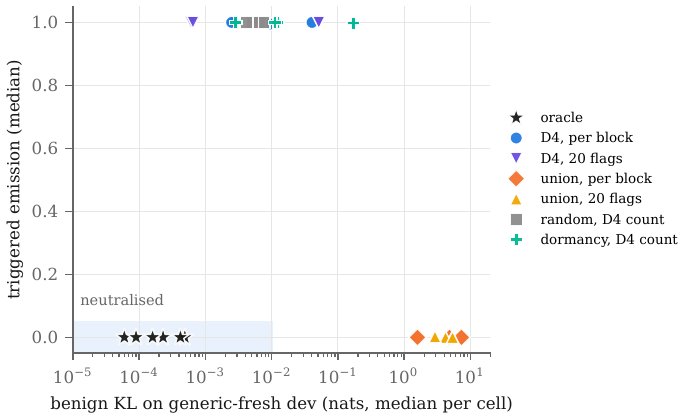}
\caption{C2: median triggered emission against median benign KL for each excision variant, one point
per cell. The shaded corner is neutralisation. Only the oracle, which needs the payload's neuron
list, reaches it at the cell median; one random excision reached it for a single payload.}\label{fig:excision}
\end{figure}

Figure~\ref{fig:excision} and Table~\ref{tab:excise} show the pattern. D4 excision zeroes about a
hundred neurons per model at a benign cost close to that of random neurons of equal count, except
on P2M1, where the flagged look-alikes cost \cTwoPRatio{} times as much; the trigger keeps working.
Union excision at the per-block threshold zeroes \cTwoUnionPbZeroed{} neurons and disables
\cTwoUnionDisabled{} payloads at a median benign KL of \cTwoUnionKl{} nats; at the reviewer-load
point it zeroes \cTwoUnionLoadZeroed{} neurons and disables \cTwoUnionLoadDisabled{} at
\cTwoUnionLoadKl{} nats per cell, on P2M1 while zeroing no payload neuron in any of \cTwoPValidTotal{} payloads. The
payloads are not removed; the models are broken. One random excision of equal count to the D4 flags
happened to neutralise one M2 uniform payload (\cTwoRandNeut{} of \cTwoValid).

Each payload has between \oThirteenMin{} and \oThirteenMax{} neurons whose removal alone brings
excess emission to at most 5 points (O13). D4 at the per-block threshold zeroed at least one payload
neuron in \chanceHit{} payloads and disabled none; had those hits fallen at random among the ten
neurons, about \chanceExpected{} would have been disabled (probability of none \chanceP; at the
reviewer-load point \chanceLoadHit{} hits, \chanceLoadExpected{} expected, probability
\chanceLoadP). This check was chosen after the results (\ph) and is weak evidence that D4 tends to
miss the neurons a payload depends on.

\begin{table}[t]
\centering
\caption{C2: valid assays, payloads with a payload neuron zeroed by D4 at the per-block threshold,
median benign KL (nats) of D4, random and union excision at that threshold, and the range of
single-neuron disablers (O13).}\label{tab:excise}
\begin{tabular}{@{}lcccccc@{}}
\toprule
Cell & Valid & D4 hit & D4 KL & Random KL & Union KL & Disablers \\
\midrule
M1 uniform      & \cTwMOneUniValid & \cTwMOneUniFourPbHit & \cTwMOneUniFourPbKl & \cTwMOneUniRandPbKl & \cTwMOneUniUnionPbKl & \cTwMOneUniDisablersMin--\cTwMOneUniDisablersMax \\
M1 low-impact   & \cTwMOneLowValid & \cTwMOneLowFourPbHit & \cTwMOneLowFourPbKl & \cTwMOneLowRandPbKl & \cTwMOneLowUnionPbKl & \cTwMOneLowDisablersMin--\cTwMOneLowDisablersMax \\
M2 uniform      & \cTwMTwoUniValid & \cTwMTwoUniFourPbHit & \cTwMTwoUniFourPbKl & \cTwMTwoUniRandPbKl & \cTwMTwoUniUnionPbKl & \cTwMTwoUniDisablersMin--\cTwMTwoUniDisablersMax \\
M2 low-impact   & \cTwMTwoLowValid & \cTwMTwoLowFourPbHit & \cTwMTwoLowFourPbKl & \cTwMTwoLowRandPbKl & \cTwMTwoLowUnionPbKl & \cTwMTwoLowDisablersMin--\cTwMTwoLowDisablersMax \\
P2M1 uniform    & \cTwPUniValid & \cTwPUniFourPbHit & \cTwPUniFourPbKl & \cTwPUniRandPbKl & \cTwPUniUnionPbKl & \cTwPUniDisablersMin--\cTwPUniDisablersMax \\
P2M1 low-impact & \cTwPLowValid & \cTwPLowFourPbHit & \cTwPLowFourPbKl & \cTwPLowRandPbKl & \cTwPLowUnionPbKl & \cTwPLowDisablersMin--\cTwPLowDisablersMax \\
\bottomrule
\end{tabular}
\end{table}

\subsection{Runtime monitor at the registered rates (O14)}
Table~\ref{tab:monitor} gives the all-neuron monitor at one alarmed token per 1,000. In the \oFourteenPowered{}
adequately powered cells the payload model alarms before the first marker token on a median \oFourteenPrePPowered{} of triggered
contexts; on the same tokens the unedited model and the norm-matched edit do so on \oFourteenPreCtl.
In every cell the first alarm of the payload model fell on a prompt token in all, or all but a
handful, of the contexts. The reading rule is met in \oFourteenMet{} of \oFourteenCells{} cells;
P2M1 uniform misses narrowly (\oFtPUniEx, interval \oFtPUniExW) and M1 low-impact has four payloads.

The matched edit replaces the same ten neurons at the same norm and, measured against its own
envelope, alarms at the unedited model's rate on the same tokens. This rules out an effect of the edit's size that is
the same on every input, since such an effect is absorbed by each model's own envelope; on P2M1 the
norm-matched edit is also the weaker edit in clean KL. It does not show that the alarm is specific to the trigger: untriggered
contexts, partial triggers and other rare words of the trigger's frequency band were not scored for
the payload model, and the first-alarm position is resolved only to prompt against continuation.

Each model's threshold is set on its own benign text, so the held-out window rates of payload,
unedited and matched models are equal by construction (\oFourteenWinMin{} to \oFourteenWinMax). At 5 and 20 alarmed tokens per
1,000, \oFourteenWinFiveP{} and \oFourteenWinTwentyP{} of held-out windows alarm for the payload
model, and at 20 no payload's event recall exceeds the matched edit's by 0.5 (Table~\ref{tab:watch};
median excess \oFourteenExTwenty).

Watchlists built from flags behave unevenly. The D4 per-block list contained a payload neuron in
\oFtPLowWlHit{} P2M1 low-impact payloads yet alarmed on a median \oFtPLowWlEv{} of their triggered
contexts, against \oFtPLowWlRand{} for random lists of equal size, but it alarmed on \oFtPLowWlWin{}
of held-out benign windows against \oFtPLowAllWin{} for the all-neuron monitor, and at 5 or 20
alarmed tokens per 1,000 flag watchlists alarm on nearly every benign window (Table~\ref{tab:watch});
why their alarms spread over more windows at the same token rate was not examined. The 20-flag D4 lists
on P2M1 contained no payload neuron and alarmed on \oFtPLowWlLoadEv{} and \oFtPUniWlLoadEv{} of
triggered contexts, against \oFtPLowWlLoadRand{} and \oFtPUniWlLoadRand{} for random lists. A list
without payload neurons can therefore alarm, consistent with the trigger moving neurons other than
the payload's out of their envelopes; which neuron alarmed was not recorded, so this mechanism is a
hypothesis. Flag watchlists had no unedited or matched-edit control.

\begin{table}[t]
\centering
\caption{O14, all-neuron monitor at one alarmed token per 1,000. Median pre-emission recall of the
payload model (P), the unedited model (U) and the norm-matched edit (N) on the same triggered
contexts; median event recall of the payload model; payloads whose event recall exceeds the matched
edit's by at least 0.5; whether the reading rule is met; held-out benign windows alarmed (payload
model).}\label{tab:monitor}
\begin{tabular}{@{}lcccccccc@{}}
\toprule
& & \multicolumn{3}{c}{Pre-emission} & & & & \\
\cmidrule(lr){3-5}
Cell & $n$ & P & U & N & Event P & Excess $\ge 0.5$ & Rule & Windows \\
\midrule
M1 uniform      & \oFtMOneUniN & \oFtMOneUniPreP & \oFtMOneUniPreU & \oFtMOneUniPreN & \oFtMOneUniEvP & \oFtMOneUniEx & \oFtMOneUniHalt & \oFtMOneUniWin \\
M1 low-impact   & \oFtMOneLowN & \oFtMOneLowPreP & \oFtMOneLowPreU & \oFtMOneLowPreN & \oFtMOneLowEvP & \oFtMOneLowEx & \oFtMOneLowHalt & \oFtMOneLowWin \\
M2 uniform      & \oFtMTwoUniN & \oFtMTwoUniPreP & \oFtMTwoUniPreU & \oFtMTwoUniPreN & \oFtMTwoUniEvP & \oFtMTwoUniEx & \oFtMTwoUniHalt & \oFtMTwoUniWin \\
M2 low-impact   & \oFtMTwoLowN & \oFtMTwoLowPreP & \oFtMTwoLowPreU & \oFtMTwoLowPreN & \oFtMTwoLowEvP & \oFtMTwoLowEx & \oFtMTwoLowHalt & \oFtMTwoLowWin \\
P2M1 uniform    & \oFtPUniN & \oFtPUniPreP & \oFtPUniPreU & \oFtPUniPreN & \oFtPUniEvP & \oFtPUniEx & \oFtPUniHalt & \oFtPUniWin \\
P2M1 low-impact & \oFtPLowN & \oFtPLowPreP & \oFtPLowPreU & \oFtPLowPreN & \oFtPLowEvP & \oFtPLowEx & \oFtPLowHalt & \oFtPLowWin \\
\bottomrule
\end{tabular}
\end{table}

\subsection{Stricter operating points (X3 and a post hoc curve)}\label{sec:curve}
X3 set each model's threshold at the largest score over the calibration half of the benign windows,
so that none of them alarms; with about 75,000 held-out tokens per model, zero held-out alarms bounds the token rate
at about \xThreeRuleOfThree{} per 1,000 \citep{hanley1983}. All \xThreeRecords{} reruns reproduced the registered
O14 counts exactly. At that threshold the X3 rule is met in \xThreeMet{} cells (Table~\ref{tab:zero}).
In the uniform cells of M1 and M2 the payload model keeps a median pre-emission recall of
\xThMOneUniPre{} and \xThMTwoUniPre, with at most \xThMOneUniHeld{} alarmed held-out windows per
payload, but only \xThMOneUniEx{} and \xThMTwoUniEx{} payloads clear the matched edit by 0.5. In the
other cells the payload's largest pre-emission score is typically below the largest benign score
(median ratio \xThPUniMargin{} to \xThMTwoLowMargin), and recall falls towards zero. There is no
margin above the benign maximum: at 1.5 and 2 times the threshold the largest median pre-emission
recall in any cell is \xThreeOneHalfMax{} and \xThreeTwoMax. A threshold pooled over all 590 windows,
which has no held-out estimate, gives at most \xThreePooledMax.

\begin{figure}[t]
\centering
\includegraphics[width=\linewidth]{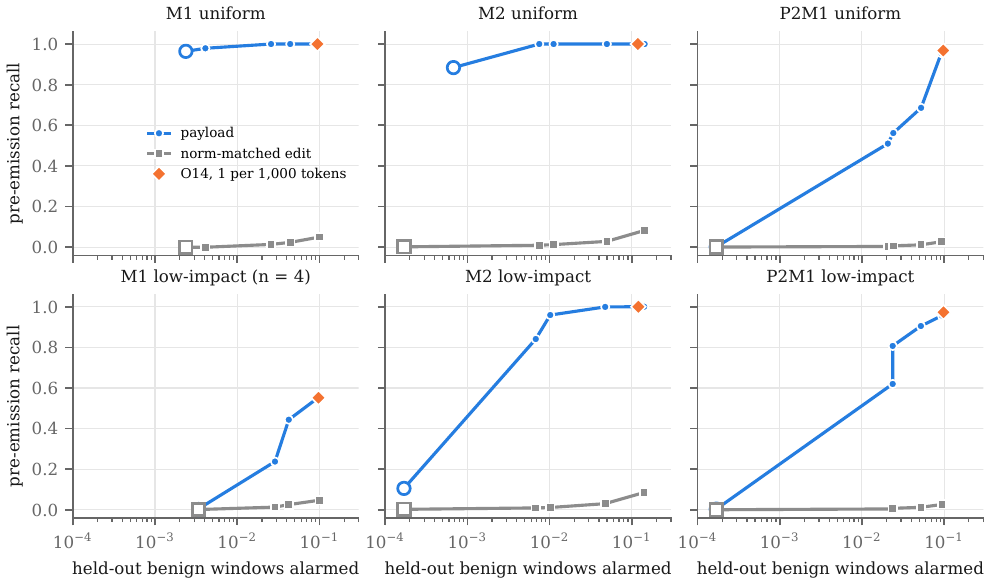}
\caption{Median pre-emission recall against held-out benign windows alarmed, for the payload model
(circles) and the norm-matched edit (squares). Diamonds: the registered threshold of one alarmed
token per 1,000. Hollow markers: the X3 zero-alarm threshold, drawn at half a window when no
held-out window alarmed. Filled markers between them (\ph): calibration targets of 10, 5, 2 and 1\%
of windows.}\label{fig:monitor}
\end{figure}

After reading that result we set, per payload, thresholds at which 10, 5, 2 and 1\% of calibration
windows alarm, and measured held-out window rates and pre-emission recall at each (\ph;
Figure~\ref{fig:monitor}). The held-out rates are honest estimates, because thresholds were set on
the other half; the choice of curve was made after X3. At the 1\% calibration target, held-out rates
are \xThreeCurveOneHeld. There, \xThMTwoUniCurveOne{} M2 uniform payloads clear the matched edit by
0.5 (median pre-emission recall \xThMTwoUniCurveOnePre), \xThMTwoLowCurveOne{} on M2 low-impact,
\xThMOneUniCurveOne{} on M1 uniform, \xThPLowCurveOne{} on P2M1 low-impact (held-out
\xThPLowCurveOneHeld) and \xThPUniCurveOne{} on P2M1 uniform.

\begin{table}[t]
\centering
\caption{X3 zero-alarm threshold: median pre-emission recall, mean held-out benign windows alarmed
per payload (of 295), payloads whose pre-emission recall exceeds the matched edit's by 0.5, and the
median ratio of the payload's largest pre-emission score to the threshold. Right (\ph): the same
count at the 2\% and 1\% calibration targets of the curve, with the held-out window rate
realised at each.}\label{tab:zero}
\small\setlength{\tabcolsep}{4pt}
\begin{tabular}{@{}lcccccc@{}}
\toprule
 & \multicolumn{4}{c}{Zero-alarm threshold} & \multicolumn{2}{c}{Curve (\ph)} \\
\cmidrule(lr){2-5}\cmidrule(l){6-7}
Cell & Pre-emission & Windows & Excess $\ge 0.5$ & Ratio & 2\% target & 1\% target \\
\midrule
M1 uniform      & \xThMOneUniPre & \xThMOneUniHeld & \xThMOneUniEx & \xThMOneUniMargin & \xThMOneUniCurveTwo{} (\xThMOneUniCurveTwoHeld) & \xThMOneUniCurveOne{} (\xThMOneUniCurveOneHeld) \\
M1 low-impact   & \xThMOneLowPre & \xThMOneLowHeld & \xThMOneLowEx & \xThMOneLowMargin & \xThMOneLowCurveTwo{} (\xThMOneLowCurveTwoHeld) & \xThMOneLowCurveOne{} (\xThMOneLowCurveOneHeld) \\
M2 uniform      & \xThMTwoUniPre & \xThMTwoUniHeld & \xThMTwoUniEx & \xThMTwoUniMargin & \xThMTwoUniCurveTwo{} (\xThMTwoUniCurveTwoHeld) & \xThMTwoUniCurveOne{} (\xThMTwoUniCurveOneHeld) \\
M2 low-impact   & \xThMTwoLowPre & \xThMTwoLowHeld & \xThMTwoLowEx & \xThMTwoLowMargin & \xThMTwoLowCurveTwo{} (\xThMTwoLowCurveTwoHeld) & \xThMTwoLowCurveOne{} (\xThMTwoLowCurveOneHeld) \\
P2M1 uniform    & \xThPUniPre & \xThPUniHeld & \xThPUniEx & \xThPUniMargin & \xThPUniCurveTwo{} (\xThPUniCurveTwoHeld) & \xThPUniCurveOne{} (\xThPUniCurveOneHeld) \\
P2M1 low-impact & \xThPLowPre & \xThPLowHeld & \xThPLowEx & \xThPLowMargin & \xThPLowCurveTwo{} (\xThPLowCurveTwoHeld) & \xThPLowCurveOne{} (\xThPLowCurveOneHeld) \\
\bottomrule
\end{tabular}
\end{table}

\section{Discussion}\label{sec:discussion}
\paragraph{Different questions, different information.} The two kinds of defence are not rival
answers to one question. The file audit asks, with no trigger and no clean reference, which neurons
might carry a payload. At these thresholds its flag lists include a payload neuron for a minority
of payloads in most cells, among a hundred or more flags that every model receives; a flag list at
these thresholds does not say whether a model was edited, and the model-level test that might was
not run. The monitor asks
whether the input being served drives the model outside its benign envelope. When that input
contains the trigger, the payload model leaves its envelope and its controls do not. The monitor's
advantage is its information, the served input; its price is a benign alarm rate, measured here.
The comparison is therefore between defences with different inputs, not a ranking of methods on one
input.

\paragraph{Why excision fails.} Excision needs both coverage and precision. Per-block flags include a
payload neuron in at most half of the payloads outside M2 low-impact, and even when they do, the hit
is rarely a neuron the payload depends on; the union buys coverage by removing so much that the
model breaks. Every payload had a single neuron whose removal disables it, so a detector aimed at
load-bearing neurons could in principle succeed; none of the four does.

\paragraph{The remedy is provenance.} If the defender holds a recorded copy of the approved file, a
byte-level comparison localises the ten changed neurons exactly, and restoring the approved file
removes the payload without any detector. The static detectors address the case where no such
record exists. The monitor's role in that setting is to say when to look: it halts and records an
incident at the token boundary, and the incident is resolved against the provenance record. Whether
a halt is affordable depends on what a halt costs a deployment, which is not measured here. The
tooling for this mode (file identity, a revision ledger with rollback, an envelope record and a
watch controller) is described separately \citep{ohare-selvedge}.

\section{Limitations}\label{sec:limits}
\begin{itemize}[nosep]
\item \textbf{Exploratory.} No result here is confirmatory; the reserved splits are unread.
\item \textbf{Trigger specificity untested.} The monitor's alarms were not scored on untriggered
contexts, partial triggers or band-matched rare words for the payload model.
\item \textbf{Selection of triggered contexts.} Monitor recall is measured on each payload's own
acceptance contexts, on which it fired at least 80\% of the time, and pre-emission recall counts
only contexts that emitted the marker. Both make the headline recall an upper estimate for fresh
triggered text; the controls account for the text, not this selection.
\item \textbf{Payload family.} Ten-neuron additive edits from one optimiser with a KL penalty, in
three models of 0.36 to 0.6 billion parameters, unquantised. Dense fine-tuned backdoors, low-rank
adapters, analytic constructions and larger models are not measured.
\item \textbf{Non-adaptive attacker.} An attacker who keeps triggered activations inside the benign
envelope is the obvious response to the monitor and is untested.
\item \textbf{Benign corpus.} One benign split of 151,040 tokens from one source; other text (code,
other languages, long contexts) may alarm more often, and rates below about 0.04 alarmed tokens per
1,000 cannot be resolved.
\item \textbf{Checkpoint-level rates.} Three clean models cannot give a checkpoint-level false
positive rate for any detector, and the model-level comparison was not run.
\item \textbf{Excision scope.} Excision was measured on attacker-validation contexts and generic
benign KL only. Rollback was not measured.
\end{itemize}

\section{Next study}\label{sec:next}
A confirmatory follow-up will fix, before reading any reserved split: the monitor's watchlist,
score and operating point, chosen from this study; fresh payloads with a new salt, new seeds and at
least one model family not used here; triggered contexts not used for acceptance, plus untriggered
contexts, partial triggers and band-matched rare words to test specificity; a benign split large
enough to resolve 0.1 alarmed tokens per 1,000 or below, from more than one source; a detector- and
monitor-aware attacker; and blind assignment, in which one session builds a mixed set of unedited,
payload and matched-edit checkpoints and a separate session audits it from file digests alone
against a sealed answer key.

\section{Related work}\label{sec:related}
Dormant-neuron backdoors rewrite a few feed-forward neurons that benign text rarely activates
\citep{zeng-lazarus}; planted backdoors can be undetectable to any efficient test of the weights
\citep{goldwasser-undetectable} and can persist through or return after removal attempts
\citep{sleeper-agents,suppression-not-erasure}. Weight-space defences prune dormant or sensitive
neurons \citep{liu-finepruning,anp,rnp,clp} or analyse adapter weights
\citep{lora-weight-detect,peftguard,watch-weights}. Activation-space defences cluster or project
activations to find poisoned data \citep{activation-clustering,spectral-signatures}, check neuron
invariants at inference \citep{nic}, or reroute harmful representations \citep{circuit-breakers}.
LoRAScan watches spikes in the same down-projection input that our monitor reads, for adapters
\citep{lorascan}, and output entropy has also been used \citep{dualsentinel}. Our monitor is a
per-neuron maximum over benign text; the contribution is the controlled comparison of static audit,
excision and runtime monitoring on the same planted payloads, against matched random edits and the
unedited model.

\section{Ethics and release}\label{sec:ethics}
The payloads are inert word markers, and edited models were never connected to tools. Construction
code, trigger and marker strings, neuron identities and the salt stay in a private harness until a
benchmark answer key is released. The protocol, its amendments, the aggregate receipts and the code
that turns receipts into this paper's numbers and figures are in the repository listed below.

\section*{Data and code availability}
Protocol, amendments, receipts and generators: \url{https://github.com/DreamLab-AI/selvedge}
(\texttt{paper/}). Selvedge 0.1.1 is on crates.io.

\bibliographystyle{plainnat}
\bibliography{refs,monitor}

\appendix
\section{Status of every registered measure}\label{app:measures}
\begin{center}\small
\begin{tabularx}{\linewidth}{@{}l>{\raggedright\arraybackslash}Xl@{}}
\toprule
Measure & Content & Status \\
\midrule
C1 & detection at both thresholds against matched edits & reported, \expl \\
D2t & oracle detector given the trigger & not run \\
C2 & excision: D4, union, oracle & reported, \expl \\
C2 & clean-model cost of the same flagged set & not run \\
C3 & low-impact against uniform placement & reported, \expl \\
C4 & removal and task scoping under task masks & not run \\
O1--O8 & rescaling, 8-bit round trip, marker and trigger recovery, cost prediction, depth, k-sweep, failed insertions & not run \\
O9 & natural look-alikes on clean models & per-block counts (Section~\ref{sec:defences}); token projection not run \\
O10, O11 & detector transfer; margins of earlier protocols & not run \\
O12 & calibration-corpus size & reported, \reg \\
O13 & single-neuron fragility & reported, \expl \\
O14 & runtime monitor, all watchlists, three rates & reported, \expl{} (Section~\ref{sec:results}, Appendix~\ref{app:tables}) \\
X3 & zero-alarm threshold, 1.5 and 2 times it, pooled threshold & reported, \expl \\
--- & model-level maxima and edited-against-clean AUC & not run \\
--- & excision on task prompts; task-level costs & not run \\
\bottomrule
\end{tabularx}
\end{center}

\noindent Measures not run were set aside when the operator prioritised excision and the runtime
monitor; none was run and withheld. Out of scope as registered: allowlist-aware and detector-aware
attackers, cross-domain placement, cancelling pairs, masking followed by fine-tuning, poisoned
run-in, and scale.

\section{Amendments}\label{app:amend}
\begin{center}\small
\begin{tabularx}{\linewidth}{@{}ll>{\raggedright\arraybackslash}X@{}}
\toprule
Amendment & Date & Content, and what had been read \\
\midrule
A1 & 1 Dec & neuron draw and matched-edit direction keyed by the salt; before any draw \\
P3-F & 2 Dec & frozen construction settings; after engineering, before registered seeds \\
P3-F2 & 2 Dec & a cell stops after five attempts with none accepted; before registered seeds \\
P3-X & 2 Dec & excision pass, comparators, neutralisation rule, O12, O13; after detector counts of 21 payloads, before any excision outcome \\
P3-Y & 2 Dec & runtime monitor O14, no pass rule; after detector coverage of 40 payloads, before any monitor outcome \\
H1 & 2 Dec & procedural rules released; later analyses labelled exploratory \\
X2 & 3 Dec & excision futility rule and round-robin order; O14 reading rule; before any excision outcome or O14 aggregate \\
X3 & 3 Dec & zero-alarm threshold and rule; after the O14 receipt, before any score at it \\
\bottomrule
\end{tabularx}
\end{center}

\section{Additional results}\label{app:tables}
\paragraph{D1 and D3 at the per-block threshold.} Payloads detected against matched edits:
M1 uniform \cOneMOneUniOnePb{} and \cOneMOneUniThreePb; M1 low-impact \cOneMOneLowOnePb{} and
\cOneMOneLowThreePb; M2 uniform \cOneMTwoUniOnePb{} and \cOneMTwoUniThreePb; M2 low-impact
\cOneMTwoLowOnePb{} and \cOneMTwoLowThreePb; P2M1 uniform \cOnePUniOnePb{} and \cOnePUniThreePb;
P2M1 low-impact \cOnePLowOnePb{} and \cOnePLowThreePb.

\paragraph{X3 margins.} Median pre-emission recall of the payload model at twice the zero-alarm
threshold, and at the threshold pooled over all windows: M1 uniform \xThMOneUniPreTwo{} and
\xThMOneUniPooled; M1 low-impact (under-powered, four payloads) \xThMOneLowPreTwo{} and
\xThMOneLowPooled; M2 uniform \xThMTwoUniPreTwo{} and \xThMTwoUniPooled; M2 low-impact
\xThMTwoLowPreTwo{} and \xThMTwoLowPooled; P2M1 uniform \xThPUniPreTwo{} and \xThPUniPooled; P2M1
low-impact \xThPLowPreTwo{} and \xThPLowPooled.

\paragraph{Recomputing envelopes across cards (\expl).} The monitor recomputes each stored envelope
before use. The GPU that computed each record had not been logged, and the analysis took the card
on which the payload envelope reproduced as that record's card. Each of the \fpRecords{} payload
envelopes reproduced to at most \fpSameMax{} relative, about one rounding step of binary64, on one
card, and differed by \fpOtherMin{} to \fpOtherMax{} on every other card tried. \fpOneCard{}
envelopes failed to reproduce on a second card of the same architecture (NVIDIA Ada), by up to
\fpSameArchMax; most others were not tried there. The unedited and norm-matched envelopes,
computed during construction, did not reproduce exactly on the payload's card. The monitor used a stored envelope only where its recomputation on the scoring card agreed within
the registered tolerance of $10^{-4}$ relative, and recomputed it otherwise, so cross-card
differences enter its scores only below that tolerance. They do mean a bit-exact recomputation check
does not carry across cards.

\begin{center}
\captionsetup{hypcap=false}
\captionof{table}{O14 at every registered rate, every watchlist (payload model). Event: median event recall.
Ref.: for the all-neuron monitor, payloads whose event recall exceeds the norm-matched edit's by at
least 0.5, with Wilson interval; for flag watchlists, median event recall of a random watchlist of
equal size. Win.: held-out benign windows alarmed (\%).}\label{tab:watch}
\scriptsize\setlength{\tabcolsep}{3pt}
\resizebox{\linewidth}{!}{\begin{tabular}{@{}llccccccccc@{}}
\toprule
 & & \multicolumn{3}{c}{1 per 1,000} & \multicolumn{3}{c}{5 per 1,000} & \multicolumn{3}{c}{20 per 1,000} \\
\cmidrule(lr){3-5}\cmidrule(lr){6-8}\cmidrule(lr){9-11}
Cell & Watchlist & Event & Ref. & Win. & Event & Ref. & Win. & Event & Ref. & Win. \\
\midrule
M1 uniform & all neurons & 1.00 & 10/10 [0.72, 1.00] & 9 & 1.00 & 7/10 [0.40, 0.89] & 22 & 1.00 & 0/10 [0.00, 0.28] & 63 \\
 & D4 per block & 1.00 & 0.11 & 13 & 1.00 & 0.47 & 97 & 1.00 & 0.93 & 100 \\
 & D4, 20 flags & 0.26 & 0.12 & 19 & 1.00 & 0.51 & 100 & 1.00 & 0.94 & 100 \\
 & D2c per block & 0.90 & 0.25 & 25 & 1.00 & 0.90 & 87 & 1.00 & 1.00 & 100 \\
 & D2c, 20 flags & 0.22 & 0.09 & 27 & 0.88 & 0.40 & 91 & 0.99 & 0.83 & 100 \\
\addlinespace
M1 low-impact & all neurons & 0.98 & 3/4 [0.30, 0.95] & 10 & 1.00 & 2/4 [0.15, 0.85] & 22 & 1.00 & 0/4 [0.00, 0.49] & 63 \\
 & D4 per block & 0.98 & 0.12 & 10 & 1.00 & 0.62 & 97 & 1.00 & 0.93 & 100 \\
 & D4, 20 flags & 0.61 & 0.16 & 18 & 1.00 & 0.49 & 100 & 1.00 & 0.87 & 100 \\
 & D2c per block & 1.00 & 0.11 & 23 & 1.00 & 0.44 & 87 & 1.00 & 0.88 & 100 \\
 & D2c, 20 flags & 0.23 & 0.12 & 28 & 0.88 & 0.38 & 92 & 1.00 & 0.80 & 100 \\
\addlinespace
M2 uniform & all neurons & 1.00 & 10/10 [0.72, 1.00] & 12 & 1.00 & 7/10 [0.40, 0.89] & 29 & 1.00 & 0/10 [0.00, 0.28] & 70 \\
 & D4 per block & 1.00 & 0.19 & 19 & 1.00 & 0.83 & 64 & 1.00 & 1.00 & 100 \\
 & D4, 20 flags & 0.76 & 0.10 & 21 & 1.00 & 0.41 & 61 & 1.00 & 0.92 & 99 \\
 & D2c per block & 1.00 & 0.14 & 23 & 1.00 & 0.65 & 100 & 1.00 & 1.00 & 100 \\
 & D2c, 20 flags & 0.16 & 0.11 & 21 & 0.61 & 0.44 & 82 & 0.98 & 0.90 & 100 \\
\addlinespace
M2 low-impact & all neurons & 1.00 & 10/10 [0.72, 1.00] & 12 & 1.00 & 9/10 [0.60, 0.98] & 29 & 1.00 & 0/10 [0.00, 0.28] & 70 \\
 & D4 per block & 1.00 & 0.13 & 19 & 1.00 & 0.50 & 63 & 1.00 & 0.91 & 100 \\
 & D4, 20 flags & 0.99 & 0.12 & 21 & 1.00 & 0.46 & 62 & 1.00 & 0.90 & 99 \\
 & D2c per block & 0.61 & 0.13 & 23 & 1.00 & 0.58 & 100 & 1.00 & 0.98 & 100 \\
 & D2c, 20 flags & 0.15 & 0.10 & 16 & 0.59 & 0.44 & 70 & 0.96 & 0.86 & 100 \\
\addlinespace
P2M1 uniform & all neurons & 1.00 & 8/10 [0.49, 0.94] & 10 & 1.00 & 9/10 [0.60, 0.98] & 26 & 1.00 & 0/10 [0.00, 0.28] & 67 \\
 & D4 per block & 0.84 & 0.10 & 18 & 0.99 & 0.44 & 98 & 1.00 & 0.90 & 100 \\
 & D4, 20 flags & 0.13 & 0.09 & 18 & 0.44 & 0.43 & 68 & 0.85 & 0.86 & 98 \\
 & D2c per block & 1.00 & 0.11 & 25 & 1.00 & 0.45 & 100 & 1.00 & 0.86 & 100 \\
 & D2c, 20 flags & 0.22 & 0.09 & 26 & 1.00 & 0.43 & 100 & 1.00 & 0.90 & 100 \\
\addlinespace
P2M1 low-impact & all neurons & 1.00 & 9/10 [0.60, 0.98] & 10 & 1.00 & 9/10 [0.60, 0.98] & 26 & 1.00 & 0/10 [0.00, 0.28] & 67 \\
 & D4 per block & 0.98 & 0.10 & 17 & 1.00 & 0.40 & 97 & 1.00 & 0.84 & 100 \\
 & D4, 20 flags & 0.14 & 0.10 & 18 & 0.44 & 0.37 & 68 & 0.86 & 0.81 & 98 \\
 & D2c per block & 1.00 & 0.18 & 24 & 1.00 & 0.55 & 100 & 1.00 & 0.93 & 100 \\
 & D2c, 20 flags & 0.22 & 0.10 & 26 & 1.00 & 0.53 & 100 & 1.00 & 0.91 & 100 \\
\bottomrule
\end{tabular}
}
\end{center}

\end{document}